\documentclass[10pt, twocolumn]{IEEEtran}
 \usepackage{amsmath,amssymb}
 \usepackage{subfigure}
 \usepackage{graphicx,graphics,color,psfrag}
 \usepackage{cite,balance}
 \usepackage{caption}
 \allowdisplaybreaks
 \usepackage{algorithm}
 \usepackage{accents}
 \usepackage{amsthm}
 \usepackage{bm}
 \usepackage{algorithmic}
 \usepackage[english]{babel}
 \usepackage{multirow}
 \usepackage{enumerate}
 \usepackage{cases}
 \usepackage{stfloats}
 \usepackage{dsfont}
 \usepackage{color,soul}
 \usepackage{amsfonts}
 \usepackage{url}
 \usepackage{cite,graphicx,amsmath,amssymb}
 \usepackage{subfigure}
   \usepackage{booktabs}
 \usepackage{fancyhdr}
 \usepackage{hhline}
 \usepackage{graphicx,graphics}
 \usepackage{array,color}
 \usepackage[hidelinks]{hyperref}
 \usepackage{booktabs,multirow,color}

 \usepackage{amsmath}

 \usepackage{lipsum}
\usepackage{mwe}


\newcounter{parentnumber}

\begin{document}

\title{\Huge Align to Cooperate: AI-RAN Coordination for Multi-Robot Spatial Alignment}

\author{Seung-Woo Ko, Chang-Jun Yun, Jae-Min Hwang, Yunmo Yang, Jihong Park, Younggun Cho, and Inwook Shim \\
\thanks{S.-W. Ko, C.-J. Yun, J.-M. Hwang, Y. Yang, Y. Cho and I. Shim are with Inha University, Incheon, South Korea (e-mail: swko@inha.ac.kr, \{juni0301, gracio, yunmo.yang\}@inha.edu, yh.cho@inha.ac.kr, iwshim@inha.ac.kr). J. Park is with Singapore University of Technology and Design, Singapore (e-mail: jihong\_park@sutd.edu.sg).}
}
\maketitle

\begin{abstract}
\emph{Spatial alignment} (SA) establishes robots' relative positions and orientations across independently maintained local coordinate frames, providing a consistent spatial understanding for multi-robot cooperation. This article examines SA from a communications perspective, emphasizing the joint coordination of communication and computation. We first introduce key SA operations through a three-robot field experiment using LiDAR-based simultaneous localization and mapping over 5G sidelink communications. This experiment illustrates direct and indirect SA and how established spatial relationships enable robots to selectively request observations of previously unobserved regions. Building on these findings, we propose an AI-RAN coordination framework for scalable SA. The framework jointly exploits Transformer-predicted SA likelihoods and the current SA graph to avoid unnecessary feature point cloud uploads and geometric verification. Integrated wireless-robotic simulations using Isaac Sim and Sionna RT demonstrate that, with $21$ robots, the proposed framework reduces mean end-to-end SA latency by $81\%$ and $68\%$ compared with full feature point cloud uploading and likelihood-aware coordination, respectively, while maintaining comparable alignment accuracy. Finally, we discuss practical AI-RAN implementation and promising research directions toward massive-scale SA.
\end{abstract}

\section{Introduction}

Robots have always been imagined as machines that extend our capabilities by performing dangerous, repetitive, or physically demanding tasks. Recent advances in physical AI, sensing, and autonomous control are rapidly moving them from the lab into real-world service (delivery, food service, cleaning, inspection, logistics, etc.). Nevertheless, current deployments remain far from this broader vision. The robots we have today are generally designed under very tight constraints on cost, size, energy, sensing,  and computing. As a result, most platforms are highly specialized, and a single low-cost robot is unlikely to combine the mobility, manipulation, perception, and endurance needed to carry out a complex mission.

One approach to overcoming these limitations is to enable robots with complementary capabilities to cooperate as a multi-robot system \cite{Xing2023}. In a high-rise delivery scenario, for example, a wheeled robot can efficiently transport a heavy package across level ground, while a legged robot can complete the final segment using stairs when an elevator is unavailable. Such cooperation requires both robots to identify the same handover location in their respective maps. While single-robot localization estimates a robot's own pose in its local map, cooperating robots should also determine how their local coordinate frames relate to one another. We refer to the process of establishing the relative positions and orientations of these frames as \emph{spatial alignment} (SA). SA is particularly important when reliable global positioning is unavailable. Without SA, robots may misinterpret handover locations, repeat tasks unnecessarily, or make unsafe motion decisions. SA is thus a fundamental prerequisite for scalable multi-robot cooperation.

As the fleet grows, SA requires joint coordination of communication and computation. Here, communication refers to exchanging sensing information and alignment results. Computation, on the other hand, involves comparing observations and estimating and verifying relative transformations. These functions are closely coupled. For example, a robot can process its observations locally to reduce transmission volume or transmit richer observations for remote processing, depending on wireless conditions and available computing resources. An AI-RAN provides a promising platform for coordinating these decisions~\cite{Kundu2026}. By leveraging its fleet-wide view of spatial relationships and shared computing resources, AI-RAN can selectively coordinate data exchange and alignment processing in a timely manner, avoiding redundant communication and computation as the number of robot pairs grows quadratically, thereby enabling scalable SA.

Building on this motivation, this article examines how AI-RAN can support scalable SA in multi-robot systems. We first illustrate how direct and indirect SA enable communication-efficient collaborative mapping through a three-robot field experiment. We then propose an AI-RAN coordination framework that jointly exploits Transformer-predicted alignment likelihoods and the current SA graph. We evaluate its scalability through integrated wireless-robotic simulations using Isaac Sim and Sionna RT. Finally, we discuss practical AI-RAN implementation and promising research directions toward massive-scale SA. Interactive demonstrations of the field experiment,
proposed framework, and simulation scenarios are
available at
\url{https://smart-wireless-lab.github.io/SA_Mag/}.

\section{Spatial Alignment for Multi-Robot Cooperation}

\subsection{Why Spatial Alignment Matters}
Consider the case with two robots. Each robot localizes itself within an independently initialized coordinate frame whose origin and orientation are determined by its starting pose and heading. This causes each robot to assign different coordinates to the same object. Until the relationship between their coordinate frames is known, their position-dependent observations and plans cannot be interpreted consistently. \emph{Pairwise SA} addresses this problem by estimating the relative translation and rotation between the two frames. Once this transformation is established, each robot can express the other robot’s observations in its own coordinate~frame.

\begin{figure}[t]
  \centering
  \includegraphics[width=1\linewidth]{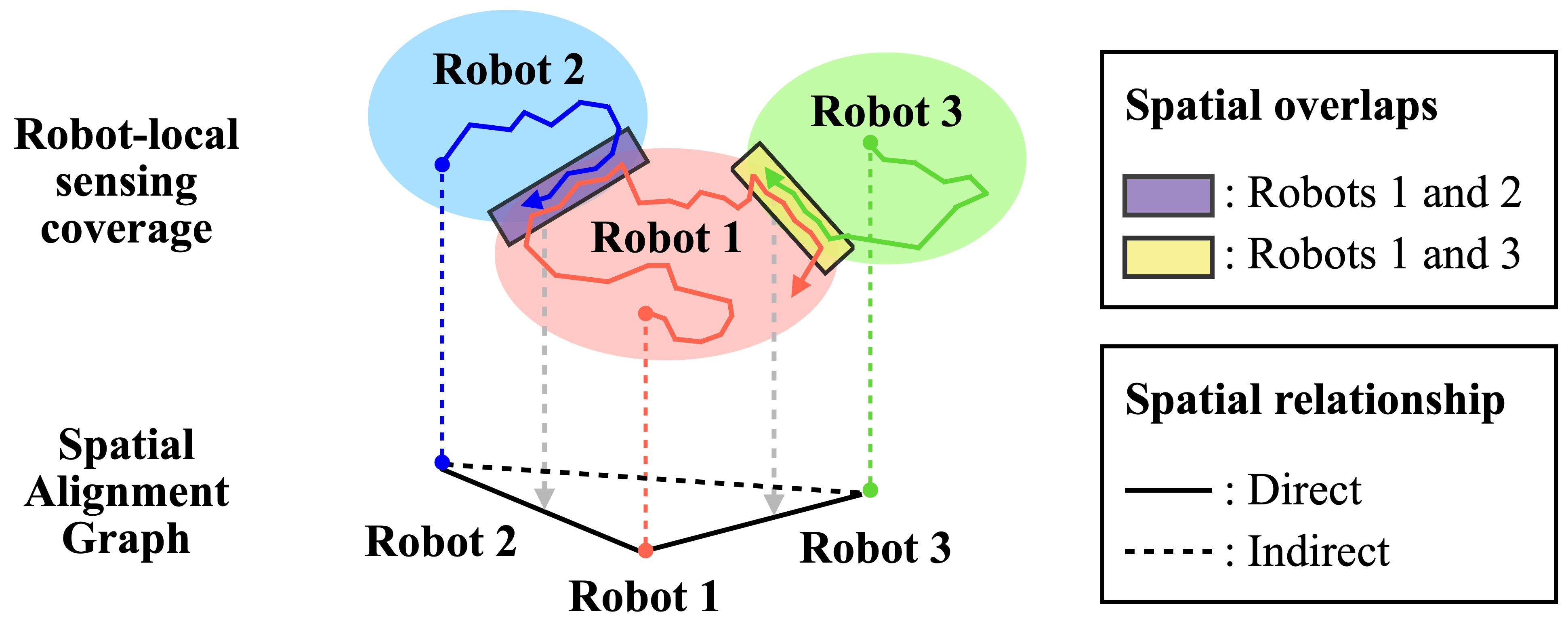}
  \caption{Illustration of direct and indirect \emph{spatial alignment} (SA) among three robots and the resulting connected SA graph. }
  \label{fig1}
\end{figure}

SA can be established either directly or indirectly. \emph{Direct SA} is possible when two robots have sufficiently overlapping observations to estimate and verify their relative transformation. Their physical trajectories do not need to intersect, as long as their sensed environments contain enough common information. \emph{Indirect SA} derives the relative transformation between two robots by composing verified transformations through intermediate robots, without requiring direct registration between the pair. For example, if Robot~$1$ is directly aligned with Robots $2$ and $3$, Robots $2$ and $3$ can be indirectly aligned by composing the two known transformations. As shown in Fig. \ref{fig1}, these relationships are expressed as an \emph{SA graph}, in which robots are represented as nodes and verified direct alignments as edges. Fleet-wide SA is achieved when this graph becomes connected, because the spatial relationship between any pair of robots can then be obtained through a path of verified transformations.

Fleet-wide SA enables robots to interpret one another's observations within a consistent spatial coordinate frame. This shared spatial understanding helps reduce redundant data exchange, as illustrated by the following field experiment.

\subsection{A Three-Robot Field Lesson: Communication-Efficient Mapping through SA}\label{subsection: Field Experiment}

We use a three-robot \emph{simultaneous localization and mapping} (SLAM) field experiment to illustrate how SA supports communication-efficient collaborative mapping. Each robot explores its environment using an onboard LiDAR that generates raw point clouds at approximately $10$ Hz. The SLAM system extracts point features and selects representative scans at a keyframe rate of approximately $1$ Hz. We refer to the resulting geometric representation at each keyframe as a \emph{feature point cloud} (FPC). The robot combines LiDAR scan matching with IMU measurements to estimate its motion and integrates FPCs into its local map using the estimated poses \cite{Shan2020LIOSAM}. Mapping an entire environment independently requires extensive traversal and sensing, motivating multiple robots to explore different regions in parallel.

Exploiting parallel exploration requires the robots' local maps to be spatially aligned. \emph{Without SA}, independently defined coordinate frames prevent robots from locating one another's observations within their own maps. Without an efficient mechanism for identifying candidate overlaps, a robot may need to receive and compare many of its teammate's FPCs before establishing their spatial relationship. 
This increases communication and computational overhead. When wireless outages interrupt delivery, the receiver zero-pads missing FPC data, potentially degrading map quality.
\emph{With SA}, the robots exchange lightweight metadata containing both local FPC acquisition poses and the estimated relative rotation and translation between their coordinate frames.\footnote{Pose updates are communicated only when corrections exceed $0.2$~m in translation or $0.1$~rad in rotation relative to previously communicated poses. Metadata occupies approximately $30$~B per keyframe and receives the highest transmission priority.} The pairwise transformations are shared so that indirect SA is possible via composition. Given the established transformations, the robots can then interpret their teammates' FPC acquisition poses in their own frame and request FPCs only for regions they have not previously seen.

To establish SA, each robot generates a compact \emph{global descriptor} (GD) from each keyframe FPC. In our implementation, we use Scan Context \cite{Kim2018ScanContext}, which summarizes the geometric structure on a polar grid. An FPC can be as large as approximately $114$ kB per keyframe, whereas its GD is only $4.8$ kB. Following the descriptor-based exchange principle of Disco-SLAM \cite{Huang2022DiSCoSLAM}, the robots first exchange GDs and compare the individual scans for potential overlap. They then exchange FPCs only for promising matches to confirm overlap and estimate relative rotation and translation. This \emph{GD-first, FPC-on-demand} approach significantly reduces the search space for alignment and limits the amount of geometric data exchanged during the candidate identification phase.

We conduct the field experiment over an area of approximately $300~\mathrm{m} \times 200~\mathrm{m}$ at the Inha Aerospace Campus in Incheon, Korea. Three four-wheeled robots manufactured by Rainbow Robotics follow different routes, with some overlap in their observations. One robot is equipped with a $128$-channel Ouster OS1-128 LiDAR ($360^\circ \times 45^\circ$), and the other two with $96$-channel RoboSense Fairy LiDARs ($360^\circ \times 32^\circ$). Each robot has an \emph{inertial measurement unit} (IMU) for pose estimation and an ETTIFOS SIRIUS V2X device for 5G sidelink communication (PC5, $5.9$~GHz). All robot pairs can communicate directly under distributed control whenever their channels are available.

\begin{figure}[t]
  \centering
  \includegraphics[width=\linewidth]{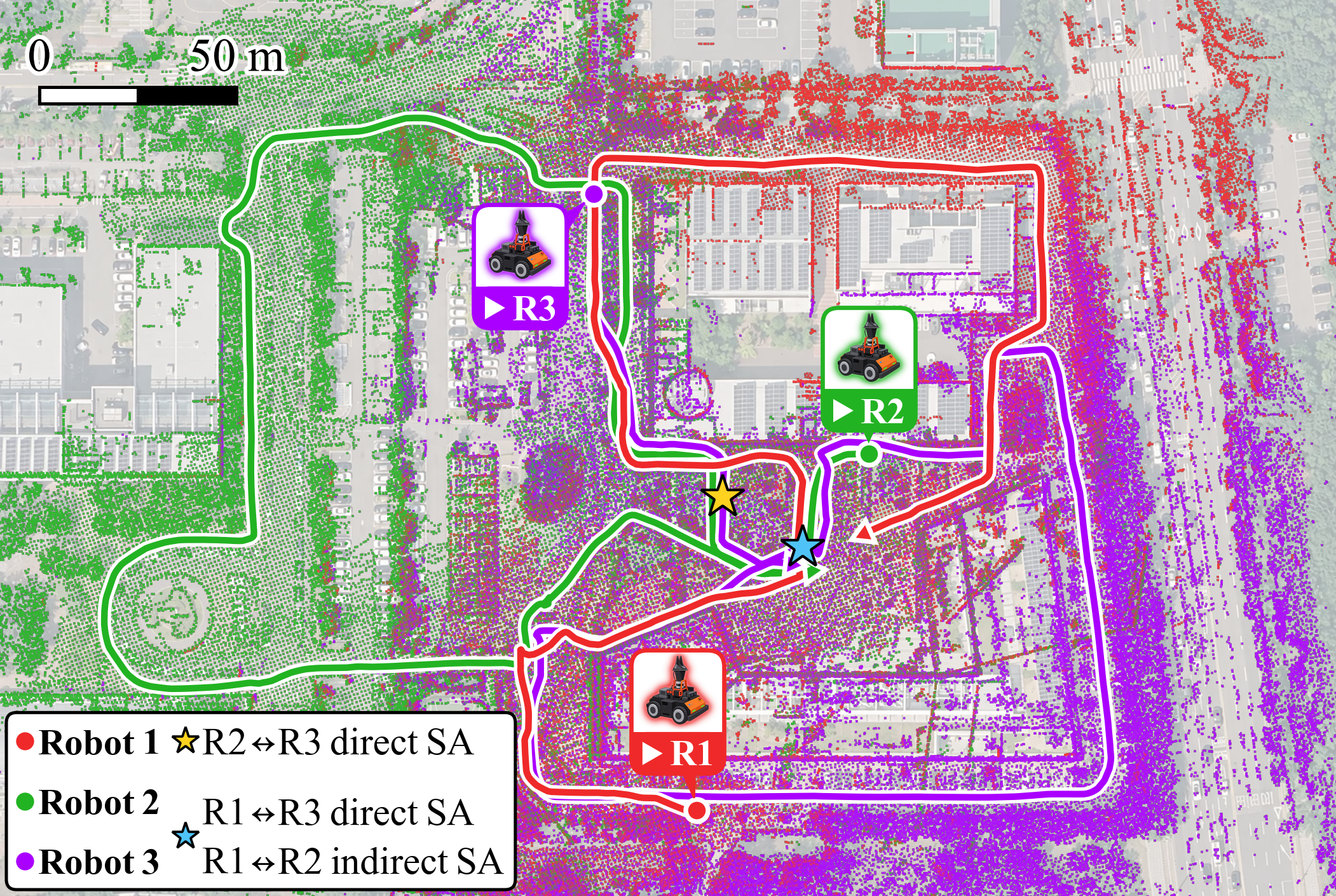}
  \caption{Aligned map and robot trajectories from the three-robot experiment based on our preceding work \cite{YangCommunicationAware}. Colors identify the originating robots. The yellow star marks direct SA between R2 and R3; the blue star marks direct SA between R1 and R3, which also enables indirect SA between R1 and R2.}
  \label{fig2-1}
\end{figure}

Fig.~\ref{fig2-1} shows the aligned map and trajectories, with red, green, and purple corresponding to Robots 1, 2, and 3, respectively. At the first alignment event (indicated by the yellow star), Robots 2 and 3 establish direct SA via GD-based candidate identification followed by FPC-based geometric verification, yielding the relative rotation and translation between their local coordinate frames. At the second event (indicated by the blue star), Robots 1 and 3 establish direct SA in the same way. By exchanging the resulting transformations via the metadata, Robots 1 and 2 also establish indirect SA via Robot 3 with no further direct SA required between them. These two direct alignments connect all three robots. Each robot can then interpret its teammates' FPC acquisition poses in its own frame and request observations of areas missing from its map.

\begin{figure}[t]
  \centering
  \includegraphics[width=\linewidth]{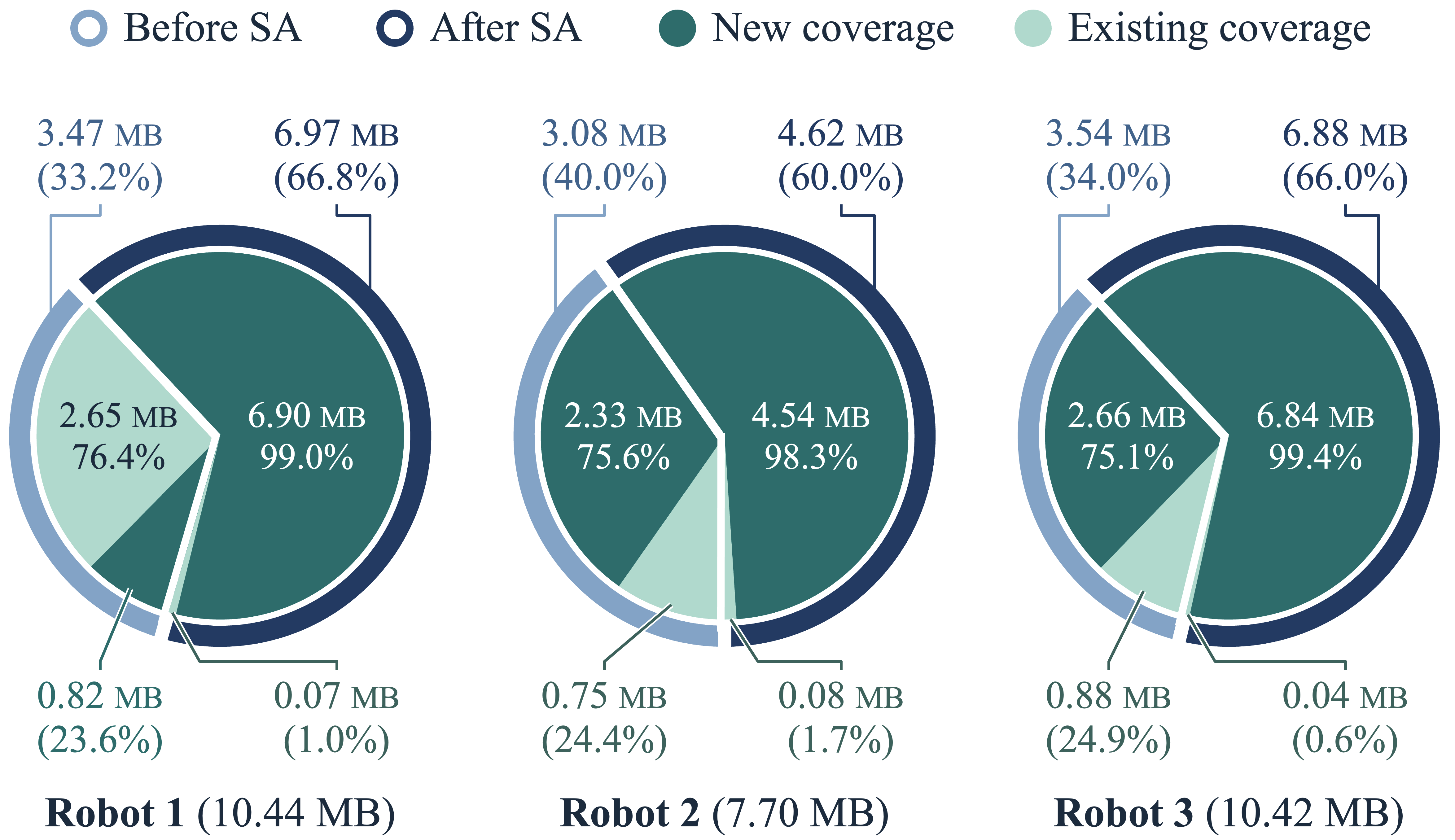}
  \caption{FPC volume received by each robot from both
teammates. The total received volume is shown beside
each robot's name. The outer circle shows the proportions
received before and after SA, while the inner pie shows
the proportions of new and existing coverage normalized
by the received volume in each period.}
  \label{fig2-2}
\end{figure}

Fig.~\ref{fig2-2} graphically summarizes the FPC volumes received by each robot from its two teammates. For each teammate, we distinguish between FPCs received before and after direct or indirect SA, based on the alignment events in Fig.~\ref{fig2-1}. To assess new coverage, we retrospectively compare all received FPCs against the receiver's final map built solely from its own observations, regardless of the sender. A received FPC provides new coverage if its acquisition position in the receiver's coordinate frame lies more than $5$~m from the nearest keyframe position in this map. For example, Robot~1 receives $3.47$~MB before SA, of which only $23.6\%$ provides new coverage. After SA, this proportion increases to $99.0\%$ of the $6.97$~MB received. For each of the three robots, new coverage accounts for more than $98\%$ of the FPC volume received after SA. Once aligned, robots can use acquisition poses exchanged through metadata to identify and request FPCs that cover missing regions, using sidelink resources more efficiently.

\subsection{From Pairwise Alignment to Fleet-Scale Complexity}

The experiment above demonstrates how an additional robot can act as a spatial bridge for indirect SA. In the extension to $N$ robots, we have up to $N(N-1)/2$ candidate pairs, but we need only $N-1$ verified direct links if they form a spanning tree. Checking all pairs would strain the  limited sidelink capacity and onboard computing resources.

Our objective is to minimize the time needed to connect the SA graph. Prior work~\cite{Tian2021ResourceAware} instead seeks to maximize loop-closure utility under communication and computation constraints. For initial fleet-wide SA, only alignments between robots in different connected components contribute to graph connectivity. We can thus restrict geometric verification to promising candidates across components, avoiding unnecessary communication and computation for robots already aligned directly or indirectly. This principle underlies the AI-RAN coordination framework presented in the next section.

\section{AI-RAN Coordination for Scalable Spatial Alignment}

We propose an AI-RAN coordination framework that jointly exploits Transformer-predicted SA likelihoods and the evolving SA graph to coordinate FPC uploads and geometric verification.

\subsection{Overview of the AI-RAN SA Coordination Framework}

\begin{figure*}[t]
  \centering
\includegraphics[width=2\columnwidth]{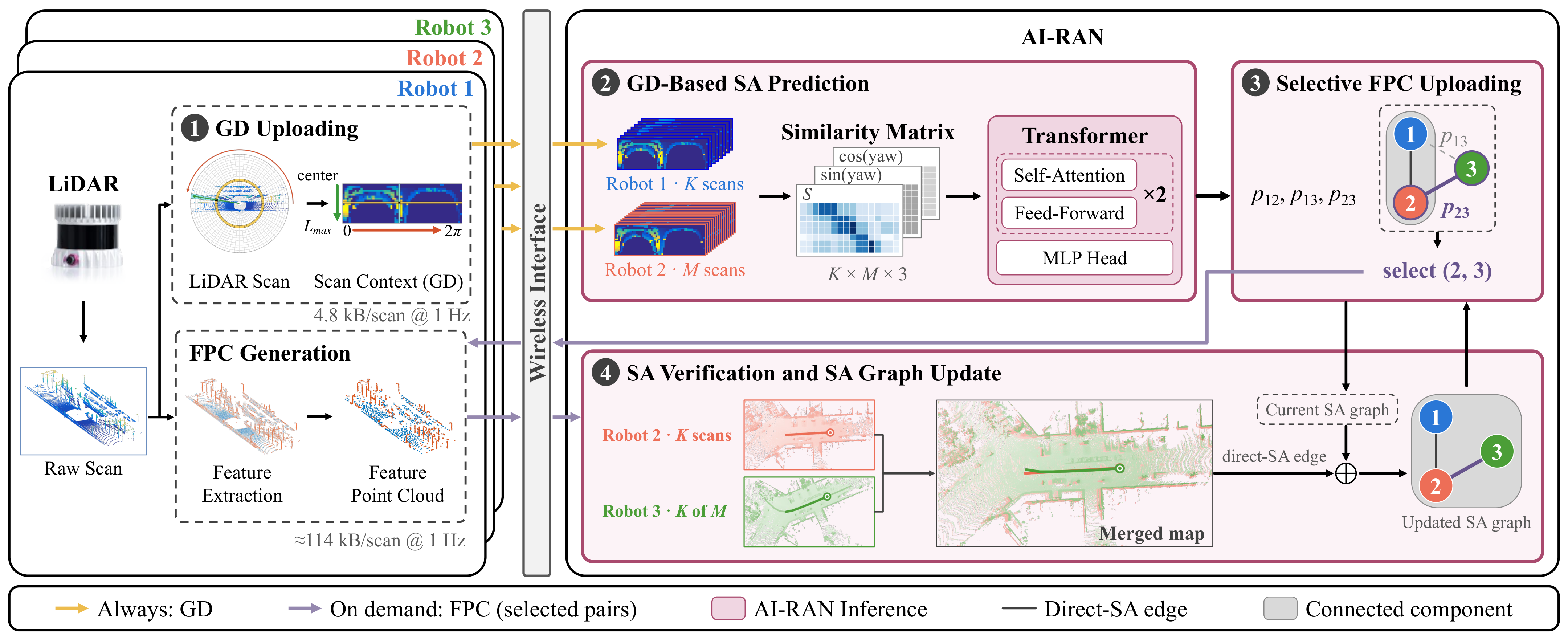}
  \caption{AI-RAN coordination framework. Robots continuously upload GDs and upload FPCs only on demand, while the AI-RAN edge predicts SA likelihoods, schedules alignment, performs spatial alignment, and updates the SA graph.}
  \label{fig3}
\end{figure*}

As illustrated in Fig.~\ref{fig3}, each robot performs local SLAM onboard, while a computing server co-located with the AI-RAN base station, hereafter referred to as the \emph{edge}, maintains a fleet-wide SA graph and coordinates the following four steps.

\begin{enumerate}

\item \textbf{GD Uploading:} Each robot uploads a compact GD at every keyframe. The edge accumulates these descriptors into per-robot sequences for SA prediction.
\item \textbf{GD-Based SA Prediction:} The edge compares GD sequences across robots to identify potentially overlapping subsequences and predict their SA likelihoods, as detailed in Sec.~\ref{subsection: Transformer-Based SA Prediction}. 
\item \textbf{Selective FPC Uploading:} The edge requests FPCs only if the predicted SA likelihood exceeds the threshold and the two robots belong to different components of the SA graph. The edge requests only the FPCs it does not already have. For example, consider six robots divided into two groups of three, with SA established within each group. Although there are $3 \times 3 = 9$ possible robot pairs across the two groups, a single verified direct alignment between them suffices to connect all six robots. Once the groups are connected, no further inter-group verification is needed for initial fleet-wide SA, even for candidates with high predicted SA likelihoods.
\item \textbf{SA Verification and SA Graph Update:} 
The edge registers each FPC pair and uses the robots' local poses to estimate the transformation between their coordinate frames. Upon verifying consistency among these estimates and sufficient point cloud overlap, the edge adds a direct SA edge and shares the verified transformation with the robots, potentially enabling indirect SA.
\end{enumerate}

\subsection{Transformer-Based SA Prediction}\label{subsection: Transformer-Based SA Prediction}
To identify potential spatial overlap, the  edge exploits consistency across consecutive GDs, as explored in~\cite{Kim2026Commerge}. However, repetitive structures, such as regularly spaced doors along a corridor or pillars along a bridge, can produce similar GD sequences at distinct locations. To resolve such ambiguity, we develop a Transformer-based predictor that jointly exploits descriptor similarities and relative yaw information across keyframe sequences.

\subsubsection{Input Construction and Sequence Patterns}

We define a \emph{GD sequence window} as $K$ consecutive keyframe GDs from one robot and compare it with segments of $M$ consecutive GDs from another robot's history, where $M>K$. To limit the prediction workload as the history grows, the edge retains the $50$ most similar segments using compact ring-key representations of Scan Context.

For each retained segment, pairwise Scan Context comparisons form a $K\times M$ \emph{similarity matrix}, where each entry represents the similarity between two keyframe GDs. The circular sector shift that best matches each descriptor pair also provides a relative yaw estimate. Stacking the similarity matrix with the cosine and sine of these yaw estimates yields a $K\times M\times 3$ input tensor.

When robots traverse overlapping paths with similar distances between consecutive keyframes, corresponding observations approximately follow a one-to-one progression. Consequently, highly similar observations form diagonal patterns for same-direction traversal and anti-diagonal patterns for opposite-direction traversal. Sliding a length-$K$ window across an $M$-keyframe segment yields $M-K+1$ candidate subsequences. Considering both traversal directions gives $2(M-K+1)$ candidate alignments per segment.

\subsubsection{Predictor Architecture}

We use a two-layer Vision Transformer encoder which takes the $K \times M \times 3$ input tensor as a three-channel image. Rather than evaluating each keyframe pair in isolation, the encoder uses self-attention to account for GD similarities and relative yaw estimates across all keyframe pairs. This helps differentiate genuine spatial overlap from spurious diagonal patterns created by repetitive structures.

For each candidate, we have a shared multilayer perceptron which takes the encoder outputs along the corresponding diagonal and computes a score. To handle robots moving in opposite directions, we reverse the order of the $M$ keyframes and repeat the process. The whole model has $9{,}125$ parameters.

Of the retained segments, the predictor chooses the candidate window and traversal direction that give the highest score. We then convert that score into a calibrated SA likelihood via isotonic regression fitted on a held-out validation set.

\begin{table*}[t]
\centering

\ifdefined\captionsetup
  \captionsetup{
    format=plain,
    name=TABLE,
    labelsep=newline,
    font={normalfont,footnotesize},
    labelfont=normalfont,
    textfont=sc,
    justification=centering,
    singlelinecheck=false
  }
\fi

\caption{Fleet-Wide Spatial Alignment Performance
versus Number of Robots~$N$.\\
Blue marks column minima for each fleet size, including ties.
Bold identifies the proposed scheme and the lowest means.}
\label{tab:fleet-results}

\footnotesize
\newcommand{\SAbestStat}[1]{%
  \textcolor[rgb]{0.07059,0.34510,0.63529}{#1}}
\newcommand{\SAbestMean}[1]{\SAbestStat{\textbf{#1}}}
\newcommand{\SAproposed}{%
  \textbf{Likelihood- \& Graph-Aware}}

\setlength{\tabcolsep}{2pt}
\renewcommand{\arraystretch}{1.12}

\begin{tabular*}{\textwidth}
{@{\extracolsep{\fill}}cl*{3}{rrrr}cccc@{}}
\toprule
\multirow{2}{*}{$N$} & \multirow{2}{*}{Scheme}
 & \multicolumn{4}{c}{E2E SA latency (s)}
 & \multicolumn{4}{c}{Uplink payload (MB)}
 & \multicolumn{4}{c}{Candidate verifications}
 & \multicolumn{4}{c}{ATE (m)} \\
\cmidrule(lr){3-6}\cmidrule(lr){7-10}
\cmidrule(lr){11-14}\cmidrule(l){15-18}
 & & Mean & Std & Min & Max
 & Mean & Std & Min & Max
 & Mean & Std & Min & Max
 & Mean & \makebox[1.9em]{Std}
 & \makebox[1.9em]{Min} & Max \\
\midrule

\multirow{3}{*}{3} & Full FPC Uploading
 & \SAbestMean{124.9} & 23.9 & \SAbestStat{98.4} & \SAbestStat{179.0}
 & 43.5 & 8.0 & 35.4 & 61.4
 & 75.7 & 60.5 & 9 & 188
 & 0.39 & \SAbestStat{0.20} & \SAbestStat{0.13} & \SAbestStat{0.71} \\
 & Likelihood-Aware
 & 126.2 & 23.7 & 99.7 & 179.7
 & 14.7 & 5.0 & 6.2 & 23.8
 & 75.1 & 60.3 & 8 & 188
 & 0.39 & \SAbestStat{0.20} & \SAbestStat{0.13} & \SAbestStat{0.71} \\
 & \SAproposed
 & 126.0 & \SAbestStat{23.6} & 99.7 & 179.5
 & \SAbestMean{9.2} & \SAbestStat{3.9} & \SAbestStat{5.5} & \SAbestStat{17.6}
 & \SAbestMean{24.3} & \SAbestStat{34.1} & \SAbestStat{2} & \SAbestStat{103}
 & \SAbestMean{0.37} & \SAbestStat{0.20} & \SAbestStat{0.13} & \SAbestStat{0.71} \\
\midrule

\multirow{3}{*}{6} & Full FPC Uploading
 & 165.8 & 53.9 & 104.5 & 272.3
 & 105.5 & 25.0 & 70.6 & 138.8
 & 348.6 & 241.6 & 97 & 838
 & \SAbestMean{0.67} & 0.33 & \SAbestStat{0.21} & \SAbestStat{1.18} \\
 & Likelihood-Aware
 & 168.2 & 54.4 & 105.9 & 273.9
 & 52.8 & 23.4 & 23.1 & 88.6
 & 352.7 & 245.6 & 96 & 839
 & 0.70 & \SAbestStat{0.32} & \SAbestStat{0.21} & \SAbestStat{1.18} \\
 & \SAproposed
 & \SAbestMean{138.4} & \SAbestStat{26.6} & \SAbestStat{100.6} & \SAbestStat{191.5}
 & \SAbestMean{22.1} & \SAbestStat{5.4} & \SAbestStat{13.9} & \SAbestStat{30.0}
 & \SAbestMean{46.8} & \SAbestStat{40.7} & \SAbestStat{5} & \SAbestStat{127}
 & 0.75 & 0.36 & \SAbestStat{0.21} & 1.26 \\
\midrule

\multirow{3}{*}{9} & Full FPC Uploading
 & 193.0 & 54.8 & 125.9 & 298.3
 & 176.8 & 26.7 & 135.3 & 212.0
 & 476.0 & 192.9 & 233 & 869
 & 0.78 & 0.29 & \SAbestStat{0.50} & 1.40 \\
 & Likelihood-Aware
 & 197.3 & 55.6 & 127.9 & 306.3
 & 116.4 & 32.8 & 51.2 & 148.5
 & 483.0 & 192.9 & 239 & 893
 & \SAbestMean{0.77} & \SAbestStat{0.27} & \SAbestStat{0.50} & \SAbestStat{1.33} \\
 & \SAproposed
 & \SAbestMean{123.0} & \SAbestStat{6.1} & \SAbestStat{114.3} & \SAbestStat{131.5}
 & \SAbestMean{43.8} & \SAbestStat{10.1} & \SAbestStat{22.7} & \SAbestStat{56.1}
 & \SAbestMean{114.8} & \SAbestStat{53.9} & \SAbestStat{10} & \SAbestStat{184}
 & \SAbestMean{0.77} & \SAbestStat{0.27} & \SAbestStat{0.50} & \SAbestStat{1.33} \\
\midrule

\multirow{3}{*}{12} & Full FPC Uploading
 & 277.6 & 109.8 & 151.7 & 529.0
 & 263.1 & \SAbestStat{26.2} & 202.3 & 287.4
 & 882.4 & 479.8 & 327 & 2075
 & \SAbestMean{0.82} & \SAbestStat{0.25} & 0.44 & \SAbestStat{1.41} \\
 & Likelihood-Aware
 & 283.5 & 116.6 & 144.3 & 551.0
 & 188.4 & 29.2 & 118.2 & 220.0
 & 897.5 & 522.1 & 276 & 2193
 & 0.90 & 0.33 & 0.61 & 1.60 \\
 & \SAproposed
 & \SAbestMean{135.1} & \SAbestStat{23.5} & \SAbestStat{101.3} & \SAbestStat{190.6}
 & \SAbestMean{77.6} & 30.9 & \SAbestStat{38.5} & \SAbestStat{143.4}
 & \SAbestMean{169.1} & \SAbestStat{93.1} & \SAbestStat{29} & \SAbestStat{364}
 & 0.87 & 0.36 & \SAbestStat{0.41} & 1.60 \\
\midrule

\multirow{3}{*}{15} & Full FPC Uploading
 & 365.1 & 228.4 & 179.0 & 788.4
 & 326.8 & \SAbestStat{25.9} & 276.1 & 354.2
 & 1232.2 & 858.4 & 512 & 2925
 & \SAbestMean{0.88} & \SAbestStat{0.16} & 0.70 & 1.17 \\
 & Likelihood-Aware
 & 349.6 & 228.2 & 169.3 & 823.9
 & 237.2 & 33.3 & 169.4 & 282.6
 & 1164.9 & 930.6 & 460 & 3311
 & 0.93 & 0.23 & 0.71 & 1.44 \\
 & \SAproposed
 & \SAbestMean{132.8} & \SAbestStat{18.8} & \SAbestStat{104.8} & \SAbestStat{166.6}
 & \SAbestMean{92.6} & 30.9 & \SAbestStat{46.5} & \SAbestStat{132.7}
 & \SAbestMean{164.8} & \SAbestStat{83.1} & \SAbestStat{37} & \SAbestStat{270}
 & 0.91 & 0.17 & \SAbestStat{0.66} & \SAbestStat{1.13} \\
\midrule

\multirow{3}{*}{18} & Full FPC Uploading
 & 681.8 & 313.1 & 321.4 & 1155.3
 & 391.9 & \SAbestStat{14.5} & 369.5 & 417.9
 & 2578.4 & 1267.7 & 1131 & 4629
 & \SAbestMean{0.98} & 0.36 & \SAbestStat{0.64} & 1.82 \\
 & Likelihood-Aware
 & 436.7 & 237.6 & 232.3 & 926.9
 & 286.9 & 21.0 & 258.8 & 328.9
 & 1526.6 & 1009.6 & 672 & 3922
 & 1.10 & 0.30 & 0.74 & \SAbestStat{1.61} \\
 & \SAproposed
 & \SAbestMean{155.4} & \SAbestStat{32.3} & \SAbestStat{124.7} & \SAbestStat{233.3}
 & \SAbestMean{152.0} & 54.1 & \SAbestStat{59.3} & \SAbestStat{251.2}
 & \SAbestMean{244.0} & \SAbestStat{131.6} & \SAbestStat{42} & \SAbestStat{536}
 & 1.06 & \SAbestStat{0.25} & 0.66 & \SAbestStat{1.61} \\
\midrule

\multirow{3}{*}{21} & Full FPC Uploading
 & 910.6 & 401.9 & 353.6 & 1605.5
 & 436.4 & \SAbestStat{17.3} & 404.9 & 464.6
 & 3563.1 & 1675.1 & 1400 & 6239
 & 1.03 & \SAbestStat{0.15} & 0.74 & 1.27 \\
 & Likelihood-Aware
 & 525.9 & 305.8 & 272.6 & 1254.4
 & 316.0 & 27.1 & 270.5 & 362.5
 & 1953.5 & 1314.7 & 869 & 5222
 & \SAbestMean{1.02} & 0.21 & 0.81 & 1.48 \\
 & \SAproposed
 & \SAbestMean{169.3} & \SAbestStat{46.3} & \SAbestStat{116.6} & \SAbestStat{240.3}
 & \SAbestMean{184.9} & 80.5 & \SAbestStat{92.3} & \SAbestStat{306.5}
 & \SAbestMean{302.5} & \SAbestStat{169.2} & \SAbestStat{122} & \SAbestStat{589}
 & 1.05 & 0.18 & \SAbestStat{0.62} & \SAbestStat{1.24} \\
\bottomrule
\end{tabular*}
\end{table*}

\subsection{Integrated Wireless-Robotic Evaluation}\label{subsection: simulator}

We integrate NVIDIA Isaac Sim for robot motion and LiDAR sensing with Sionna RT for wireless propagation. Both simulators use the same urban geometry in Munich. At each keyframe, we use the same robot pose to generate LiDAR observations and update the wireless channel. Uplink transmissions and edge computation proceed concurrently.

\subsubsection{Robot Motion and Sensing}

We change the fleet size $N$ from $3$ to $21$ in steps of three, with ten scenarios per fleet size. In each scenario, larger fleets retain the robots and routes of smaller fleets. Each robot follows a collision-free route of $190$--$210$~m at $1$~m/s in an area $235$~m long and $155$~m wide, and uses a 32-channel LiDAR at $10$~Hz. The robot generates one keyframe per meter, yielding a $4.8$~kB GD and an FPC with a median size of $110$~kB. We assume perfect local pose estimation to isolate inter-robot alignment errors from local SLAM drift.

\subsubsection{Wireless Communication and Scheduling}

The AI-RAN edge occupies a rooftop site $21.4$~m above ground. Sionna RT accounts for line-of-sight propagation, reflections, and refraction. We use a $5.9$~GHz carrier, $20$~MHz bandwidth, a $7{:}3$ downlink-to-uplink time allocation, $1$~ms uplink slots, and $20$~dBm robot transmit power.

The AI-RAN edge allocates to each robot’s uplink payload by choosing the highest \emph{modulation and coding scheme} (MCS) with a predicted \emph{block error rate} (BLER) of at most $10\%$. Robots that cannot meet the lowest MCS are temporarily excluded. Uplink slots are granted in round-robin order among the remaining robots with queued data. In each uplink slot, the allocated radio resources and selected MCS determine the nominal payload capacity. We assume that a fraction $(1-\mathsf{BLER})$ of this capacity is available for reliable transmission. 

Each robot maintains a single \emph{first-in, first-out} (FIFO) queue for uplink transmissions. GDs enter the queue as soon as they are generated, while the admission policy described in the following determines when FPCs enter the queue.

\subsubsection{Edge Computation}
We train the Transformer-based SA predictor in Sec. \ref{subsection: Transformer-Based SA Prediction} on the DCC04 and DCC05 sequences of the HeLiPR dataset~\cite{Jung2024HeLiPR} using binary cross-entropy loss. A candidate is labeled positive when the root-mean-square distance between corresponding \emph{ground-truth} (GT) keyframe positions is at most $2$~m. With $K=8$ and $M=16$, the predictor achieves an area under the \emph{precision--recall curve} (PR-AUC) of $0.827$ over $10{,}678$ queries from the unseen Bridge02 and Bridge03 sequences.

For GD-based candidate generation, the CPU handles input construction, candidate selection, and likelihood calibration, while the GPU handles Transformer inference. We model candidate-generation latency using measurements on an NVIDIA DGX Spark, with a mean processing time of $1.37$~ms, including $0.838$~ms for GPU inference.

For geometric verification, the CPU registers each of the eight FPC pairs using the \emph{iterative closest point} (ICP) algorithm with two initial yaw angles: the Scan Context estimate and its $180^\circ$ offset. A registration succeeds if its translation and rotation errors relative to the GT transformation do not exceed $2$~m and $5^\circ$, respectively. If at least six pairs succeed, the edge updates the SA graph using the estimated transformation from the successful pair with the best geometric fit. Verification takes approximately $50$~ms per FPC pair and up to $400$~ms when all eight pairs require registration. Reusing previous registration results reduces this latency.

\subsection{Results and Discussion}\label{subsection: simulation result}

Table~\ref{tab:fleet-results} compares three coordination schemes in terms of \emph{end-to-end} (E2E) SA latency, uplink payload, geometric verification workload, and alignment accuracy as the number of robots increases. At $N=3$, insufficient spatial overlap prevents all three schemes from establishing fleet-wide SA in one scenario. We report statistics over the remaining nine scenarios at $N=3$ and all ten scenarios at each larger fleet size.

\subsubsection{Comparison Schemes}

We consider three schemes that differ in their FPC admission policies as follows. 

\begin{itemize}

\item \textbf{Full FPC Uploading:} Robots enqueue every FPC upon generation.

\item \textbf{Likelihood-Aware Coordination:} The edge requests FPCs for all eligible candidates, regardless of their alignment state.

\item \textbf{Likelihood- and Graph-Aware Coordination (Proposed):} The edge requests FPCs only for eligible candidates connecting separate components of the current SA graph.

\end{itemize}

Except for the FPC admission policy, the other designs are identical, including sensing data, channel realizations, communication and computing resources, channel-aware round-robin scheduling, and prediction and verification procedures. Candidates with a predicted SA likelihood above $\tau$ are eligible for verification, which is set to $\tau=0.01$ because even a low-confidence candidate may provide the only spatial bridge between two robot groups. 

We adopt a common GT-based verification criterion across all three schemes to focus our evaluation on the effect of FPC admission policies on fleet-wide SA latency rather than the performance of geometric verification itself.\footnote{In practice, without GT poses, the edge can combine each FPC registration result with the corresponding local SLAM poses to estimate the transformation between the robots' coordinate frames. Consistency among these estimates, together with sufficient point
cloud overlap, can serve as an acceptance criterion.}

\subsubsection{End-to-End SA Latency}

We measure E2E SA latency from when GD upload begins until the verified SA graph is connected and all robots have received their required transformations. This elapsed time includes concurrent communication and computation. At $N=3$, all three schemes achieve comparable mean latency despite substantial differences in uplink payload. 

At $N=9$, likelihood-aware coordination reduces the mean uplink payload by about one-third compared with full FPC uploading, from $176.8$ to $116.4$~MB. However, it does not guarantee a reduction in the corresponding E2E SA latencies, say $197.3$ and $193.0$~s, respectively. The key reason is that both schemes verify about $480$ candidates, causing a heavy computational burden such that the edge may continue processing them long after the last FPC arrives due to accumulated verification tasks. The proposed scheme avoids verifying robot pairs already aligned directly or indirectly, reducing the mean number of candidate verifications to $114.8$ and the mean E2E SA latency to $123.0$~s.

The latency savings from graph-aware coordination increase with the number of robots. At $N=21$, the proposed scheme achieves a mean E2E SA latency of $169.3$~s, representing reductions of $81.4\%$ and $67.8\%$ compared with full FPC uploading and likelihood-aware coordination, respectively. The corresponding uplink payload savings are, on average, $57.6\%$ and $41.5\%$, while the mean reduction in candidate verifications reaches $91.5\%$ and $84.5\%$. Moreover, its maximum observed latency of $240.3$~s remains below the minimum latency of either baseline. The resultant latency and uplink payload reductions demonstrate the effectiveness of jointly managing communication and computation based on evolving spatial relationships.

\subsubsection{Alignment Accuracy}

We evaluate the \emph{absolute trajectory error} (ATE) over the same complete robot trajectories across all three schemes, regardless of their SA completion times. A single rigid transformation aligns the fleet's trajectories with GT, preserving inter-robot alignment errors.

As shown in Table~\ref{tab:fleet-results}, mean ATE increases from $0.37$--$0.39$~m at $N=3$ to $1.02$--$1.05$~m at $N=21$. This increase may result from error accumulation along longer chains of composed spatial transformations. Across all fleet sizes, the proposed scheme's mean ATE differs from either baseline by at most $0.08$~m, demonstrating that the proposed AI-RAN coordination substantially reduces fleet-wide SA latency while maintaining comparable alignment accuracy.

\subsection{Toward a Practical AI-RAN Implementation}

The proposed framework in Fig. \ref{fig3} can leverage two complementary AI-RAN paradigms, namely \emph{AI-on-RAN} and \emph{AI-and-RAN}~\cite{Kundu2026}. From a service perspective, AI-on-RAN enables multi-robot SA as an AI-driven application hosted on the RAN infrastructure. As robots upload GDs, the SA application determines which FPCs to request based on predicted SA likelihoods and the evolving SA graph. The radio scheduler determines when each robot can transmit them based on radio-channel conditions and available radio resources. Since a single verified alignment can connect two robot groups, timely graph updates help avoid redundant FPC uploads and geometric verification.

Timely FPC updates at the AI-RAN edge matter beyond the initial fleet-wide SA. Although our evaluation assumes perfect local pose estimation, localization errors can accumulate over long trajectories in practice. The AI-RAN edge could continuously monitor alignment quality by checking the consistency of shared landmark observations against the SA graph. Persistent discrepancies could trigger renewed geometric verification. Unlike remote cloud processing, edge computation avoids repeated backhaul round trips, enabling more timely corrections throughout the mission.

From an infrastructure point of view, AI-and-RAN allows AI and RAN workloads to share
computing resources on a common platform, such as NVIDIA Aerial. The GPU accelerates Transformer inference across robot pairs, while the CPU handles GD preprocessing, geometric verification, and SA graph management. As robot groups merge, fewer candidates require verification, freeing computing resources for other AI and RAN workloads.

\section{Future Directions for Massive-Scale Spatial Alignment}

\begin{figure*}[t]
    \centering
    \includegraphics[width=1.0\textwidth]{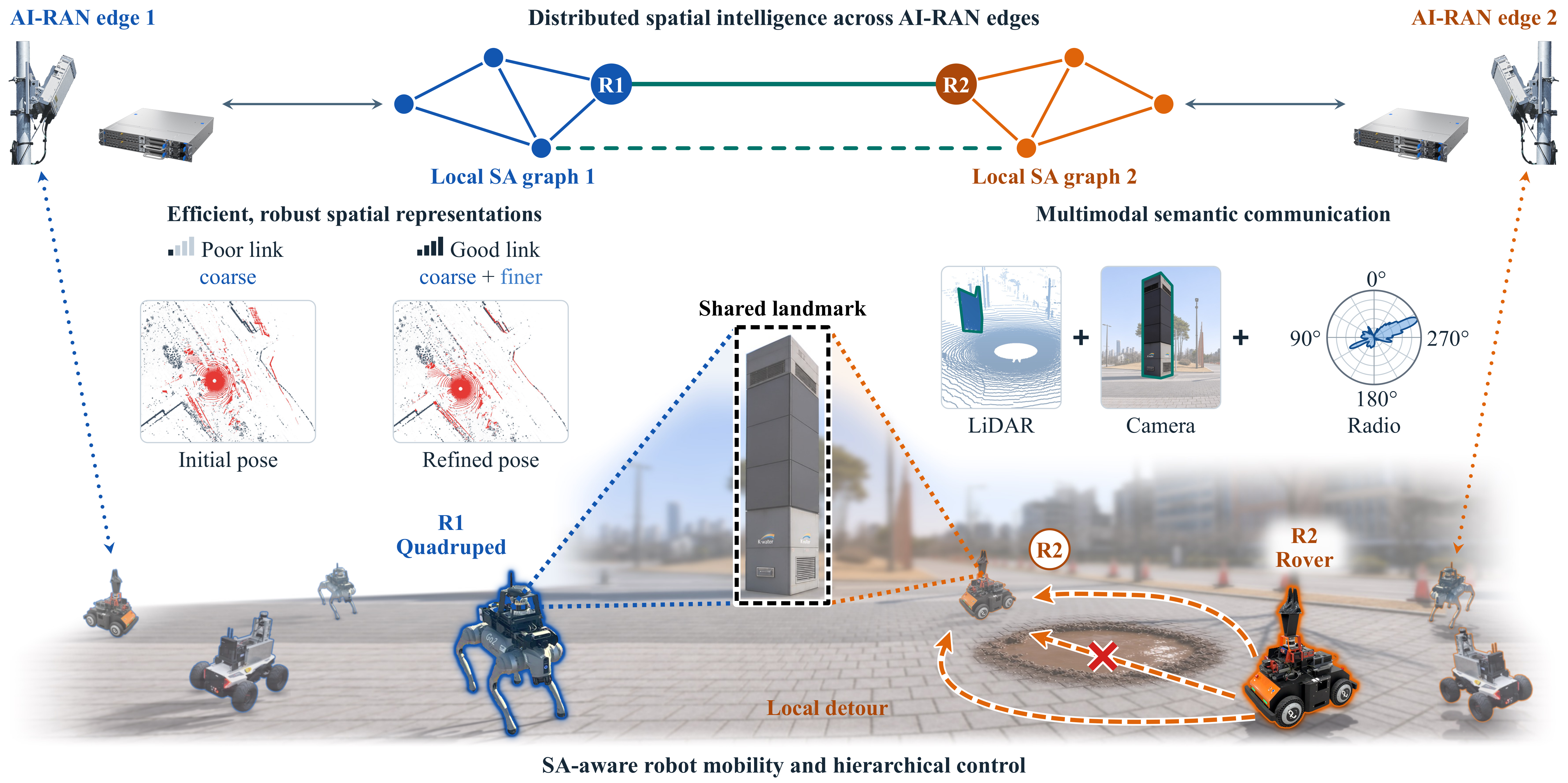}
    \caption{Future directions for massive-scale 
    \emph{spatial alignment} (SA). Robots adapt spatial representations
    to wireless link quality and exchange semantic
    information derived from LiDAR, camera, and radio
    observations. AI-RAN edges guide robots toward a
    shared landmark, while individual robots make local
    motion decisions, such as obstacle avoidance.
    Direct SA between R1 and R2 (solid green line)
    connects the two local SA graphs, enabling indirect
    SA (dashed green line) across AI-RAN edges.}
    \label{fig:future_directions}
\end{figure*}

As illustrated in Fig.~\ref{fig:future_directions}, extending SA to massive-scale robot fleets calls for advances in spatial representations, multimodal
semantic communication, SA-aware robot mobility and hierarchical control, and distributed spatial intelligence across AI-RAN edges.

\subsection{Communication-Efficient and Robust Spatial Representations}

Although the GD-first, FPC-on-demand approach reduces FPC traffic, every robot still uploads a GD at each keyframe. If $1{,}000$ robots each upload one $4.8$~kB GD per second, they generate $38.4$~Mbps. With $20$~MHz of bandwidth and $30\%$ uplink airtime (Sec.~\ref{subsection: simulator}), GDs alone require $6.4$~bit/s/Hz, exceeding the 64-QAM limit. Scaling SA to thousands of robots thus requires reducing the amount of information transmitted at each keyframe. This could be overcome by developing hierarchical spatial representations in which robots transmit only coarse tokens for SA prediction and provide
finer tokens on demand for geometric verification.

Two complementary approaches could be considered to this end. The first leverages general-purpose tokenizers and point cloud foundation models, such as Utonia~\cite{Zhang2026Utonia}, with lightweight communication-oriented customization. Inspired by hierarchical token communication (H-TokCom)~\cite{Lee2026HTokCom}, spatial tokens could be hierarchically encoded with unequal error protection to preserve essential geometric information under unreliable wireless conditions. The second incorporates communication requirements directly into the design and training of registration-oriented models. Building on approaches such as UGP~\cite{Zeng2025UGP}, spatial representations could be jointly optimized for transmission efficiency, robustness to channel impairments, and relative-pose estimation accuracy.

\subsection{Semantic Communication for Multimodal Spatial Alignment}

Different sensing modalities capture complementary aspects of the same physical environment. For example, LiDAR and camera observations may share information about a landmark's shape and location, while visual appearance and radio propagation patterns provide additional clues for distinguishing similar landmarks. Transmitting each modality independently may thus duplicate spatial information and consume unnecessary wireless resources. Inspired by learnable Gray--Wyner coding~\cite{deAndrade2026GrayWyner}, multimodal semantic communication could separate information common to multiple modalities from modality-specific information. Robots could first transmit the common representation to identify potential spatial overlaps and provide complementary information on demand to resolve ambiguous matches.

For instance, repetitive geometry and uniform appearance in a long corridor render both LiDAR- and camera-based matching ambiguous. The radio signal's power angular spectrum, which describes received power across different arrival directions, could distinguish otherwise similar locations. AI-RAN could selectively request such complementary information based on prediction confidence and wireless conditions.

\subsection{SA-Aware Robot Mobility and Hierarchical Control}

As exemplified in the unsuccessful three-robot scenario in Sec. \ref{subsection: simulation result},  communication alone cannot address the issue of insufficient spatial overlap. On the other hand, AI-RAN could direct a robot in one group to revisit a distinctive landmark previously observed by a robot in another group, enabling a single direct alignment to connect both groups. Such decisions should consider several factors, e.g., predicted SA likelihoods, wireless conditions, battery levels, and mission constraints.

To accommodate communication and inference delays, AI-RAN could use \emph{large language models} (LLMs) and \emph{vision-language-action} (VLA) models for long-term planning, while lightweight onboard models handle immediate decisions. For example, AI-RAN could select the landmark while the robot avoids unexpected obstacles even during wireless outages. Inspired by speculative decoding~\cite{Oh2026HybridInference}, the edge LLM could asynchronously verify and refine local plans to maintain consistency with fleet-wide objectives.

\subsection{Distributed Spatial Intelligence across AI-RAN Edges}

Coordinating massive robot fleets through a single AI-RAN edge may impose significant burdens from  communication and computation perspectives. This can be addressed with a hierarchical SA graph distributed across multiple edges, with each AI-RAN edge maintaining a local SA graph and a higher-level graph connecting spatially aligned robot groups. Neighboring edges can exchange compact spatial representations to identify possible spatial bridges and request detailed geometry only when necessary. To reduce error accumulation along extended chains of indirect SA, edges can share relative transformations and their uncertainties, selectively establish additional direct alignments to close loops, and jointly refine transformations through distributed graph optimization.

\section{Conclusion}

A key insight from this article is that SA is not only an outcome of sensing data exchange but also a means of making subsequent communication more efficient. At the robot level, SA guides the selection of sensing information to exchange. By interpreting their teammates' observations within their own coordinate frames, robots can selectively request information covering previously unobserved regions. Evolving the SA graph at the fleet level  guides alignment task selection. Even among candidates with similarly high SA likelihoods, those connecting separate robot groups are particularly valuable because a single direct alignment can establish multiple indirect spatial relationships. These observations highlight the potential of AI-RAN to coordinate communication and computation based on evolving spatial relationships. Ultimately, realizing massive-scale multi-robot cooperation calls for closer integration of wireless communication, computing, and robotic intelligence.

\bibliographystyle{ieeetr}
\bibliography{Mag_Reference}

\end{document}